\documentclass[11pt,a4paper]{article}

\usepackage[margin=2.5cm]{geometry}
\usepackage[T1]{fontenc}
\usepackage[utf8]{inputenc}
\usepackage{lmodern}
\usepackage{amsmath,amssymb,bm}
\usepackage{graphicx}
\usepackage{booktabs}
\usepackage[tableposition=top,skip=10pt]{caption}
\usepackage{authblk}
\usepackage{xcolor}
\usepackage{listings}
\usepackage[numbers,sort]{natbib}
\usepackage[colorlinks=true,linkcolor=blue!50!black,citecolor=blue!50!black,urlcolor=blue!50!black]{hyperref}

\graphicspath{{figures/}}

\newcommand{\dd}{\,\mathrm{d}}
\newcommand{\Kn}{\mathrm{Kn}}
\newcommand{\vect}[1]{\bm{#1}}

\title{Differentiable Kinetic Solvers in JAX: From Rarefied Gas Dynamics to Neutral
Transport in Fusion Divertors}
\author[1,2,*]{Satyvir Singh}
\author[3]{Chandra Pal}
\affil[1]{Institute for Applied and Computational Mathematics, RWTH Aachen University,\protect\\
52062 Aachen, Germany\rule[-2.2pt]{0pt}{0pt}}
\affil[2]{Department of Mathematics, Graphic Era Deemed to be University,\protect\\
Dehradun 248002, Uttarakhand, India\rule[-2.2pt]{0pt}{0pt}}
\affil[3]{School of Management, IILM University, Greater Noida 201306,\protect\\
Uttar Pradesh, India}
\date{}

\begin{document}
\maketitle
\begingroup
\renewcommand\thefootnote{\fnsymbol{footnote}}
\footnotetext[1]{Corresponding author: \texttt{singh@acom.rwth-aachen.de}}
\endgroup

\begin{abstract}
Deterministic kinetic solvers for rarefied gases and for neutral atoms in fusion divertors
are developed in JAX, so that each solver is compiled as a whole and can be differentiated.
Three methods are considered: a discontinuous Galerkin (DG) discrete-velocity method for the
BGK equation, a unified gas-kinetic scheme (UGKS) for all flow regimes, and a steady
DG--discrete-ordinates method for neutral transport in a divertor leg. They are verified by
manufactured and exact solutions, by discrete conservation and by statistical comparison with
independent Monte Carlo particle codes. The DG solvers converge at the design order $p+1$. A
discrete Maxwellian makes the collision operator conservative to round-off on every velocity
grid tested, where the sampled Maxwellian gives moment errors of up to $4\times10^{-2}$, and
double-Gauss ordinates remove a second-order error in the wall fluxes. The UGKS is applied to
the Sod shock tube for Knudsen numbers from $10^{-5}$ to $10$, to normal shocks at Mach 8 and
10 and to the lid-driven cavity at $\Kn=1$. In the divertor leg the neutral density agrees with
$6.4\times10^6$ Monte Carlo histories within the statistical error. Implicit differentiation
of the transport solve gives gradients and adjoint sensitivity maps at the cost of about one
extra solve, which is used to optimise the position of a pumping duct.
\end{abstract}


\section{Introduction}\label{sec:intro}

The Boltzmann equation and its model approximations describe particle transport over a wide
range of physical regimes. The Knudsen number $\Kn=\lambda/L$, the ratio of the mean free path
to a macroscopic length, measures how far a flow is from local equilibrium. For $\Kn\to0$
collisions dominate and the Euler or Navier--Stokes equations apply; for $\Kn\gtrsim1$
particles stream freely and only a kinetic description is correct \cite{bird1994}. Many
applications span both limits in a single domain. Examples are a shock wave in a rarefied gas,
a micro-channel, and the divertor of a tokamak or stellarator, where dense, cold recycling
plasma near the target plates coexists with neutral atoms whose mean free path can exceed the
size of the divertor \cite{stangeby2000}.

Two families of numerical methods are in use. Stochastic particle methods, such as Direct
Simulation Monte Carlo (DSMC) \cite{bird1994} and, for neutral atoms at the plasma edge, the
EIRENE code \cite{reiter2005}, are flexible and robust, but their results are noisy and their
cost grows sharply in the collisional regime. Deterministic methods discretise the
distribution function in velocity space. They are free of noise, converge systematically and
are well suited to steady problems and to sensitivity analysis, but they require care with
conservation, velocity quadrature and stiffness.

For rarefied gases the collision integral is often replaced by the relaxation model of
Bhatnagar, Gross and Krook (BGK) \cite{bgk1954} or by its extension by Shakhov
\cite{shakhov1968}. Mieussens \cite{mieussens2000} showed how to discretise the BGK equation in
velocity so that conservation and entropy dissipation hold on the discrete level. The unified
gas-kinetic scheme (UGKS) of Xu and Huang \cite{xuhuang2010}, which builds on the gas-kinetic
scheme for the Navier--Stokes equations \cite{xu2001}, removes the restriction of time step
and cell size to the collision scales. Its wave--particle variants were developed by Liu et
al.\ \cite{liu2020} and Zhu et al.\ \cite{zhu2019}. For linear transport, discontinuous
Galerkin (DG) methods were introduced by Reed and Hill \cite{reedhill1973} and later extended
to nonlinear conservation laws \cite{cockburnshu2001}; together with discrete ordinates they
are a standard tool of neutron transport \cite{lewismiller1984,adamslarsen2002}.
For rarefied gases, DG methods have also been combined with higher-order constitutive models
instead of a discretised velocity space: Singh \cite{singh2018} and Singh et al.\
\cite{singh2022} developed a three-dimensional modal DG method for the second-order
Boltzmann--Curtiss-based model of diatomic and polyatomic gases and applied it to rarefied and
microscale flows from the subsonic to the hypersonic regime.

Array programming with automatic differentiation offers a new way to write such solvers.
Discrete velocities and ordinates are independent advection problems that are coupled only
through moments, so they map directly onto the vectorisation and compilation transformations of
JAX \cite{jax2018}. Because JAX programs can also be differentiated, and linear solves can be
differentiated implicitly \cite{blondel2022}, gradients of a computed quantity with respect to
boundary conditions or entire cross-section profiles become available at little extra cost.
This is attractive for design problems such as divertor pumping. The value of such gradients
depends, however, on the correctness of the underlying solver, so quantitative verification
\cite{roache2002,oberkampfroy2010} is an essential part of the work.

This chapter develops three kinetic solvers in a common JAX framework; the source code is openly
available \cite{singh2026jax}. The objectives are
threefold: (i) to state the kinetic models and their discretisation, including the treatment
of discrete conservation and of half-range wall integrals; (ii) to verify the solvers with
manufactured solutions, exact solutions and independent Monte Carlo codes, the latter by a
statistical test rather than a visual comparison; and (iii) to apply them to rarefied flows
from the continuum to the free-molecular regime and to neutral transport in a divertor leg,
including a gradient-based design example. The chapter is organised as follows.
Section~\ref{sec:models} presents the kinetic models; Sect.~\ref{sec:method} describes the
numerical methods; Sect.~\ref{sec:verification} reports the verification studies;
Sect.~\ref{sec:results} discusses the results; and Sect.~\ref{sec:conclusions} summarises the
conclusions.

\section{Kinetic models and governing equations}\label{sec:models}

\subsection{BGK equation}\label{sec:bgk}

Let $f(x,\xi,t)$ be the distribution function of particles with velocity $\xi$. The BGK model
\cite{bgk1954} replaces the Boltzmann collision integral by relaxation towards a local
Maxwellian $g$,
\begin{equation}\label{eq:bgk}
\frac{\partial f}{\partial t}+\xi\,\frac{\partial f}{\partial x}=\frac{g-f}{\tau},\qquad
g=\frac{\rho}{(2\pi RT)^{1/2}}\exp\!\left(-\frac{(\xi-U)^2}{2RT}\right),
\end{equation}
where $\tau$ is the relaxation time and the density $\rho$, velocity $U$ and energy $E$ are
the moments
\begin{equation}\label{eq:moments}
\vect W=(\rho,\rho U,E)^{\top}=\int\vect\psi f\dd\xi,\qquad
\vect\psi=\bigl(1,\xi,\tfrac12\xi^2\bigr)^{\top}.
\end{equation}
Because $g$ has the same mass, momentum and energy as $f$, the collision term conserves them
exactly,
\begin{equation}\label{eq:compat}
\int\vect\psi\,\frac{g-f}{\tau}\dd\xi=\vect 0.
\end{equation}
A discrete method has to preserve this property on its velocity grid, which does not happen
automatically (Sect.~\ref{sec:dmaxwell}).

For realistic gases $\tau=\mu/p$ with the variable-hard-sphere (VHS) viscosity
$\mu\propto T^{\omega}$, where $\omega=0.81$ for argon. The Knudsen number enters through a
reference viscosity linked to the VHS mean free path \cite{bird1994}. The BGK model gives a
Prandtl number of one; the Shakhov model \cite{shakhov1968} corrects this and fits into the
same framework. In one space dimension the internal and transverse degrees of freedom
$\zeta$ are carried by the reduced distributions $h=\int f\dd\zeta$ and
$b=\int\zeta^2f\dd\zeta$ \cite{xuhuang2010}.

\subsection{Neutral transport in a divertor leg}\label{sec:neutralmodel}

\begin{figure}[t]
\centering
\includegraphics{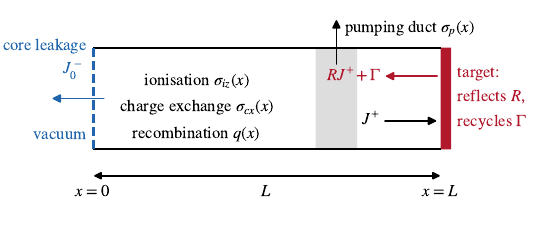}
\caption{One-dimensional divertor leg of length $L$: vacuum boundary at $x=0$ (upstream,
towards the core), target at $x=L$ with reflectivity $R$ and recycling flux $\Gamma$,
volumetric pumping duct $\sigma_p(x)$.}
\label{fig:leg}
\end{figure}

Neutral atoms in a divertor are born by recycling of plasma ions at the target plates and by
volume recombination. They are lost by ionisation, by pumping and by escape upstream towards
the core \cite{stangeby2000}. Charge exchange with ions replaces a neutral atom by one with
the velocity of the ion, so to leading order it acts as a scattering event. Along a
one-dimensional divertor leg (Fig.~\ref{fig:leg}) the steady one-speed transport equation for
the angular flux $\psi(x,\mu)$, with direction cosine $\mu$, reads
\begin{equation}\label{eq:neutral}
\mu\,\frac{\partial\psi}{\partial x}+\sigma_t(x)\,\psi
=\frac{\sigma_{cx}(x)}{2}\,\phi+\frac{q(x)}{2},\qquad
\phi=\int_{-1}^{1}\psi\dd\mu,\qquad
\sigma_t=\sigma_{iz}+\sigma_{cx}+\sigma_p .
\end{equation}
Here $\sigma_{iz}$, $\sigma_{cx}$ and $\sigma_p$ are the inverse mean free paths for
ionisation, charge exchange and volumetric pumping, and $q$ is the recombination source. With
unit speed, $\phi$ is the neutral density.

The model omits the energy dependence of charge exchange and neutral--neutral collisions. It
does contain the two features that make the problem numerically hard: optically thick charge
exchange near the target, where the scattering ratio $c=\sigma_{cx}/\sigma_t$ approaches one,
and half-range boundary integrals of a distribution that is discontinuous at $\mu=0$.

\subsection{Boundary conditions}\label{sec:bc}

The upstream boundary is a vacuum, and the target re-emits atoms diffusely:
\begin{equation}\label{eq:wallbc}
\begin{cases}
\psi(0,\mu)=0, & \mu>0 \quad\text{(vacuum, upstream)},\\[4pt]
\psi(L,\mu)=\dfrac{R\,J^{+}+\Gamma}{\int_{-1}^{0}|\mu'|\dd\mu'}, & \mu<0\quad\text{(target)},
\end{cases}
\qquad J^{+}=\int_0^1\mu\,\psi(L,\mu)\dd\mu .
\end{equation}
A fraction $R$ of the incident current $J^{+}$ is reflected, the rest $(1-R)J^{+}$ is pumped
at the wall, and the recycling flux $\Gamma$ is added. Cosine-law emission corresponds to an
isotropic incoming angular flux. In the rarefied-flow problems solid walls are treated in the
same way: they emit a Maxwellian at the wall temperature whose density follows from zero net
mass flux.

\subsection{Quantities of interest}\label{sec:qoi}

\paragraph{Particle balance.} Integrating Eq.~\eqref{eq:neutral} over angle and space gives
\begin{equation}\label{eq:balance}
\int_0^Lq\dd x+\Gamma=
\underbrace{\int_0^L\sigma_{iz}\phi\dd x}_{\text{ionised}}
+\underbrace{\int_0^L\sigma_p\phi\dd x+(1-R)J^{+}}_{\text{pumped}}
+\underbrace{J_0^{-}}_{\text{core leakage}}
\end{equation}
with $J_0^{-}=\int_{-1}^{0}|\mu|\,\psi(0,\mu)\dd\mu$, which a conservative discretisation must satisfy to round-off.

\paragraph{Pumping and its sensitivity.} The design objective $J$ is the number of pumped
atoms, i.e.\ the pumped term of Eq.~\eqref{eq:balance}. Besides derivatives with respect to
scalar parameters, the functional derivative $\delta J/\delta\sigma_{cx}(x)$ is computed. It
shows where along the leg a change of the plasma profile affects pumping.

\section{Numerical methods}\label{sec:method}

\subsection{Programming model}\label{sec:jax}

JAX \cite{jax2018} traces pure Python functions on arrays into compiled XLA programs. Four
groups of transformations are used throughout:
\begin{itemize}
\item \emph{Compilation} (\texttt{jit}): a whole time integration or steady solve becomes one
program. The mesh, basis and quadrature are compile-time constants.
\item \emph{Vectorisation} (\texttt{vmap}): a function written for one discrete velocity is
mapped over all of them, and a Monte Carlo run over independent random keys.
\item \emph{Structured loops} (\texttt{lax.scan}, \texttt{lax.while\_loop}): time steps,
transport sweeps and particle events are expressed without Python loops, so the compilation
time does not grow with their number.
\item \emph{Differentiation} (\texttt{grad}, \texttt{jvp}): exact derivatives of any scalar
output. Linear solves are differentiated implicitly (Sect.~\ref{sec:implicit}).
\end{itemize}
All computations use double precision, since the convergence studies reach errors of
$10^{-12}$.

\subsection{Discontinuous Galerkin discretisation of the BGK equation}\label{sec:dg}

Velocity space is replaced by a uniform grid $\{\xi_m\}$ with trapezoidal weights $w_m$, which
is spectrally accurate for Gaussian tails. Each discrete velocity $a=\xi_m$ is then an
independent advection problem. On an element of width $h$ with reference coordinate
$s\in[-1,1]$ the solution is expanded in Legendre polynomials, $u_h=\sum_{j=0}^{p}c_jP_j(s)$,
and testing with $P_i$ gives
\begin{equation}\label{eq:dg}
\frac{h}{2i+1}\,\frac{\mathrm dc_i}{\mathrm dt}
=a\sum_{j=0}^{p}S_{ij}c_j-\Bigl[\hat F_{k+1/2}P_i(1)-\hat F_{k-1/2}P_i(-1)\Bigr],\qquad
S_{ij}=\int_{-1}^{1}P_jP_i'\dd s ,
\end{equation}
with the upwind flux $\hat F=\tfrac12a(u^-+u^+)-\tfrac12|a|(u^+-u^-)$
\cite{reedhill1973,cockburnshu2001}. The mass matrix is diagonal, so the right-hand side
consists of a few dense array operations. The transport operator of the BGK equation is the
advection operator mapped over velocities:
\begin{lstlisting}
transport = jax.vmap(dg_advection_rhs, in_axes=(0, 0, None, None))
rhs = transport(f, v_grid, h, basis) + (equilibrium(f) - f) / tau
\end{lstlisting}
The collision term is evaluated at the $p+1$ Gauss nodes of every element and projected back
to Legendre modes. This transform is exact, so the projection introduces no conservation
error. Time integration uses the fourth-order, ten-stage strong-stability-preserving
Runge--Kutta method of Ketcheson \cite{ketcheson2008}.

\subsection{Discrete Maxwellian}\label{sec:dmaxwell}

Sampling the continuous Maxwellian on the velocity grid satisfies Eq.~\eqref{eq:compat} only
up to the velocity-quadrature error. Following Mieussens \cite{mieussens2000}, the equilibrium
is instead sought in the form
\begin{equation}\label{eq:dmaxwell}
\mathcal E_m=\exp\bigl(a_0+a_1\xi_m+a_2\xi_m^2\bigr),\qquad
\sum_mw_m\vect\psi(\xi_m)\,\mathcal E_m=\sum_mw_m\vect\psi(\xi_m)\,f_m ,
\end{equation}
and the three coefficients are found by Newton's method, starting from the continuous
Maxwellian. The Jacobian is a $3\times3$ matrix of discrete moments of $\mathcal E$, so an
iteration is cheap and is vectorised over all quadrature nodes. Four iterations are used. The
result is positive, conserves the moments to round-off, and is an exact steady state whenever
$f$ is itself a discrete Maxwellian. One right-hand-side evaluation becomes two to four times
more expensive.

\subsection{Unified gas-kinetic scheme}\label{sec:ugks}

Explicit discrete-velocity methods require $\Delta t\lesssim\tau$ and
$\Delta x\lesssim\lambda$, which is prohibitive near the continuum limit. The UGKS
\cite{xuhuang2010,liu2020} removes both restrictions by building the interface flux from the
integral solution of Eq.~\eqref{eq:bgk} along characteristics,
\begin{equation}\label{eq:integral}
f(x_{j+1/2},t,\xi)=\frac1\tau\int_0^tg(x',t',\xi)\,e^{-(t-t')/\tau}\dd t'
+e^{-t/\tau}f_0(x_{j+1/2}-\xi t,\xi),
\end{equation}
with $x'=x_{j+1/2}-\xi(t-t')$. The initial distribution $f_0$ is reconstructed with limited
slopes, and the equilibrium $g$ is expanded in space and time around the interface equilibrium,
with slopes that follow from the macroscopic gradients and the compatibility condition
\cite{xu2001}. The time-integrated interface distribution gives the microscopic flux of $f$
and, through its moments, the macroscopic flux of $\vect W$.

The update proceeds in two stages. First $\vect W^{n+1}$ is computed from the macroscopic
fluxes, which gives $g^{n+1}$ and $\tau^{n+1}$ explicitly. Then $f$ is updated with its flux
difference $\Delta F$ and an implicit collision term,
\begin{equation}\label{eq:ugks}
f^{n+1}=\left(1+\frac{\Delta t}{2\tau^{n+1}}\right)^{-1}
\left[f^n+\Delta F+\frac{\Delta t}{2}\left(\frac{g^{n+1}}{\tau^{n+1}}
+\frac{g^n-f^n}{\tau^n}\right)\right],
\end{equation}
so the time step is not limited by $\tau$.

\paragraph{Signs in the printed scheme.} Reproducing the scheme of \cite{liu2020} required two
sign corrections. As printed, the trapezoidal collision update (their Eq.~6) subtracts the
collision term at the new time, which would drive $f$ away from equilibrium;
Eq.~\eqref{eq:ugks} uses the sign of \cite{xuhuang2010}. Their integral solution (Eq.~9)
subtracts the free-transport term, whereas their later equations are consistent only with the
plus sign of Eq.~\eqref{eq:integral}.

\subsection{Discrete ordinates and transport sweeps}\label{sec:sweeps}

Equation~\eqref{eq:neutral} is discretised with ordinates $\mu_n$, weights $w_n$ and the modal
DG method in $x$ \cite{reedhill1973,lewismiller1984}. For $\mu_n>0$ the local system on element
$k$ is
\begin{equation}\label{eq:local}
\Bigl[\mu_n\vect P(1)\vect P(1)^{\top}-\mu_n\vect S+\vect M^{(k)}_{\sigma_t}\Bigr]\vect c_{n,k}
=\vect r_{n,k}+\mu_n\,\psi^{\mathrm{in}}_{n,k}\,\vect P(-1),
\end{equation}
where $\vect M^{(k)}_{\sigma_t}$ is the mass matrix weighted with $\sigma_t$ and $\vect r$ the
projected source; the case $\mu_n<0$ mirrors it. The elements are visited in the direction of
flight, each using the outflow trace $\psi^{\mathrm{in}}$ of its upwind neighbour. Such a sweep
is a \texttt{lax.scan} over the elements that carries the traces of all ordinates of one sign:
\begin{lstlisting}
def forward(psi_in, xs):                  # all mu > 0, one element
    ainv, r = xs
    c = jnp.einsum("nij,nj->ni", ainv, r + (mu_p * psi_in)[:, None] * p_minus)
    return c @ p_plus, c                  # outflow trace, coefficients

psi_wall, c_pos = jax.lax.scan(forward, jnp.zeros(n_half), (Ainv_pos, rhs_pos))
\end{lstlisting}
The wall condition~\eqref{eq:wallbc} depends only on the forward sweep, so one forward and one
backward sweep invert the streaming and removal operator exactly. The scheme is locally
conservative, and the discrete form of Eq.~\eqref{eq:balance} holds to round-off.

\paragraph{Charge-exchange source.} Let $\vect K$ denote the linear map that sweeps the source
$\sigma_{cx}\phi/2$, and $\vect b$ the sweep of the external sources. The density solves
\begin{equation}\label{eq:gmres}
(\vect I-\vect K)\,\vect\phi=\vect b .
\end{equation}
Source iteration, $\vect\phi^{(\ell+1)}=\vect K\vect\phi^{(\ell)}+\vect b$, follows the
particles through one additional collision per iteration. Its error decays like $c^{\ell}$, so
it stalls in the charge-exchange-dominated regime of a dense divertor \cite{adamslarsen2002}.
Equation~\eqref{eq:gmres} is therefore solved with GMRES \cite{saadschultz1986}, applying
$\vect K$ matrix-free, and source iteration is kept as a check.

\paragraph{Angular quadrature.} The currents $J^{+}$ and $J_0^{-}$ are half-range integrals of a
function that jumps at $\mu=0$. A full-range Gauss--Legendre rule is not exact for them even
for polynomial integrands, and its error decays only algebraically. A double-Gauss set, i.e.\
Gauss--Legendre points on each half range \cite{sykes1951}, is exact for polynomials on each
half and is used in all production runs.

\subsection{Implicit differentiation}\label{sec:implicit}

Any output $J(\vect\phi,\vect\theta)$ of the neutral solver can be differentiated with respect
to parameters $\vect\theta$ in the operator or the sources. With
$\vect A=\vect I-\vect K(\vect\theta)$,
\begin{equation}\label{eq:adjoint}
\frac{\mathrm dJ}{\mathrm d\vect\theta}=\frac{\partial J}{\partial\vect\theta}
+\vect\lambda^{\top}\left(\frac{\partial\vect b}{\partial\vect\theta}
-\frac{\partial\vect A}{\partial\vect\theta}\vect\phi\right),\qquad
\vect A^{\top}\vect\lambda=\left(\frac{\partial J}{\partial\vect\phi}\right)^{\!\top}.
\end{equation}
One transposed solve is needed per gradient, independent of the number of parameters. JAX
applies this rule to its GMRES solver automatically \cite{blondel2022}; the Krylov iterations
themselves are not differentiated.

\subsection{Monte Carlo reference solvers}\label{sec:mc}

Two independent particle codes provide reference solutions. The first is a conservative
particle method for the BGK equation. The second solves the neutral transport problem without
a mesh, in the spirit of EIRENE \cite{reiter2005}: particles are born from $q$ or at the
target, fly between collisions by delta tracking \cite{woodcock1965} with a majorant
$\sigma_{\max}$, and at a tentative collision undergo ionisation, pumping or charge exchange
with the probabilities $\sigma/\sigma_{\max}$, or continue unchanged. The density is tallied
with the collision estimator. All particles advance by one event per iteration of a
\texttt{lax.while\_loop}, and independent replicas are generated with \texttt{vmap}.

\section{Verification}\label{sec:verification}

The solvers are checked in four steps: convergence rates, discrete conservation, the accuracy
of the wall quadrature and of the iterative solution, and a statistical comparison with the
particle codes. The gradients are verified separately.

\subsection{Order of accuracy}\label{sec:order}

\begin{table}[t]
\centering
\caption{Observed convergence orders in $L^2$ on the finest pair of meshes; the expected
order is $p+1$.}
\label{tab:orders}
\small
\begin{tabular}{lrrrrrr}
\toprule
case & elements & $p=0$ & $p=1$ & $p=2$ & $p=3$ & $p=4$ \\
\midrule
advection & 64--128 & -- & 2.12 & 3.00 & 4.00 & 5.00 \\
neutral transport, MMS & 32--64 & 0.99 & 2.00 & 3.00 & 4.00 & -- \\
\bottomrule
\end{tabular}
\end{table}

\begin{figure}[t]
\centering
\includegraphics[width=\textwidth]{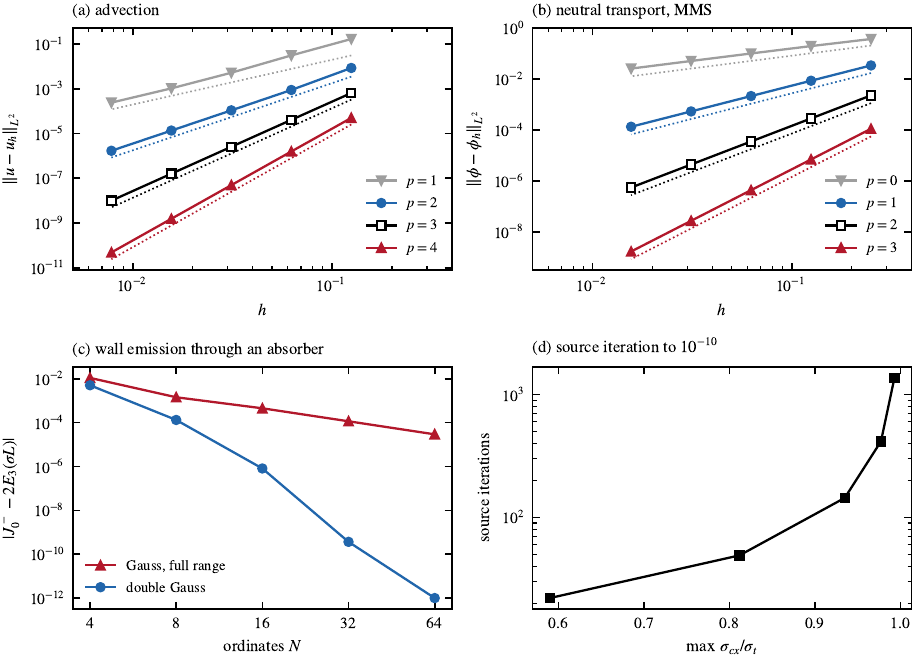}
\caption{Verification. (a) DG advection, $L^2$ error after one period vs $h$ for $p=1$--$4$.
(b) Neutral transport with a manufactured solution, $p=0$--$3$ (dotted: reference slopes
$p+1$). (c) Error of the wall leakage through a pure absorber against $2E_3(\sigma L)$.
(d) Source iterations vs the maximum scattering ratio.}
\label{fig:verif}
\end{figure}

The DG advection operator is tested with a smooth periodic solution. For neutral transport the
method of manufactured solutions (MMS) \cite{roache2002,oberkampfroy2010} is used: the solution
$\psi=\sin(\pi x)(1+\mu/2)$ is imposed through a source term with a spatially varying
$\sigma_{cx}$. Table~\ref{tab:orders} lists the observed orders, and Fig.~\ref{fig:verif}(a)
and (b) show the errors. All cases converge at the optimal rate $p+1$. For the BGK equation
the exact free-streaming solution $\rho=1+0.3\sin(2\pi x)\,e^{-2\pi^2t^2}$ is reproduced at the
same rate, and mass, momentum and energy drift by at most $7\times10^{-13}$ up to $t=0.25$.

\subsection{Conservation of the collision operator}\label{sec:conservation}

\begin{table}[t]
\centering
\caption{Largest moment of the BGK collision term (exact value zero) for the sampled and for
the discrete Maxwellian. $N_v$ velocities on $[-\xi_{\max},\xi_{\max}]$; gas with mean velocity
$U$ and temperature $T$ plus spatial perturbations.}
\label{tab:dmaxwell}
\small
\begin{tabular}{rrrrrr}
\toprule
$N_v$ & $\xi_{\max}$ & $U$ & $T$ & sampled & discrete \\
\midrule
96 & 12 & 0 & 1   & $4.1\times10^{-15}$ & $9.4\times10^{-16}$ \\
96 & 12 & 3 & 2   & $1.2\times10^{-7}$  & $1.1\times10^{-14}$ \\
32 & 6  & 2 & 1.5 & $3.8\times10^{-2}$  & $3.6\times10^{-15}$ \\
24 & 5  & 1 & 1   & $4.1\times10^{-3}$  & $1.1\times10^{-15}$ \\
\bottomrule
\end{tabular}
\end{table}

Table~\ref{tab:dmaxwell} compares the sampled with the discrete Maxwellian. On the wide,
centred grid of the benchmark computations both are conservative to round-off, which is why
the defect of the sampled Maxwellian is easily missed. On coarser or narrower grids, and for a
moving gas, its moment error reaches $3.8\times10^{-2}$. The discrete Maxwellian stays at
round-off in every case. Newton's method converges quadratically: from an initial moment error
of $5\times10^{-3}$ the error is $3\times10^{-5}$, $6\times10^{-10}$ and $10^{-15}$ after one,
two and three iterations.

\subsection{Angular quadrature and iterative solution}\label{sec:angular}

For cosine-law emission through a pure absorber the leakage at the far side equals
$2E_3(\sigma L)$, where $E_3$ is the exponential integral. Figure~\ref{fig:verif}(c) shows the
error for $\sigma L=1.3$. Double-Gauss ordinates reach $8\times10^{-7}$ with 16 points and
$10^{-12}$ with 64, whereas the full-range rule converges at second order and is still at
$3\times10^{-5}$ with 64. On the divertor leg of Sect.~\ref{sec:res-neutrals}, 16 double-Gauss
ordinates agree with 256 to six digits.

GMRES and source iteration converge to the same solution within $3\times10^{-11}$. The number
of source iterations rises from 22 to 1368 as the maximum scattering ratio increases from 0.59
to 0.99 (Fig.~\ref{fig:verif}d), which confirms that a Krylov method is needed in the
charge-exchange-dominated regime.

\subsection{Statistical comparison with particle codes}\label{sec:zscore}

\begin{figure}[t]
\centering
\includegraphics{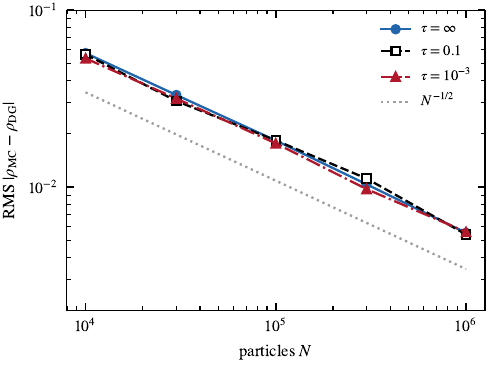}
\caption{BGK equation: RMS density difference between single particle runs and the DG solution
vs the number of particles, for the three regimes of Fig.~\ref{fig:bgk}.}
\label{fig:mcconv}
\end{figure}

Let $\bar y_i$ be the mean of a Monte Carlo tally in cell $i$ over $N_r$ independent replicas
and $s_i$ its sample standard deviation. If the deterministic value $y_i$ is correct, the
standardised differences
\begin{equation}\label{eq:z}
z_i=\frac{\bar y_i-y_i}{s_i/\sqrt{N_r}}
\end{equation}
are approximately standard normal. Their root mean square $z_{\mathrm{RMS}}$ over the cells
should be close to one, and integrated quantities should lie within a few standard errors.
This test detects biases that are smaller than the line width of a plot.

It also tests the particle code. In the near-continuum BGK problem the first comparison gave
deviations of five to seven standard errors. The cause was not the DG solver but the particle
method, whose Maxwellian is constant in each collision cell and therefore adds a numerical
diffusion that grows with the cell size. With four times finer collision cells
$z_{\mathrm{RMS}}$ fell to about 1.2. With this setting the difference between particle and DG
solutions decreases as $N^{-1/2}$ (Fig.~\ref{fig:mcconv}), with fitted slopes of $-0.51$,
$-0.50$ and $-0.50$ for $\tau=\infty$, $0.1$ and $10^{-3}$. The discretisation error of the DG
solution is thus below the particle noise even at $10^6$ particles.

\subsection{Gradients}\label{sec:gradcheck}

The derivatives of the pumping $J$ with respect to $R$ and to the duct position agree with
central finite differences to a relative $10^{-6}$. The same holds for a directional derivative
with respect to the full $\sigma_{cx}$ profile, computed both in forward and in reverse mode.

\section{Results and discussion}\label{sec:results}

The rarefied-gas problems are discussed first, in order of increasing complexity: smooth BGK
flows, the Sod shock tube, the normal shock and the lid-driven cavity. Neutral transport in the
divertor leg and its optimisation follow.

\subsection{BGK flow across Knudsen regimes}\label{sec:res-bgk}

\begin{figure}[t]
\centering
\includegraphics[width=\textwidth]{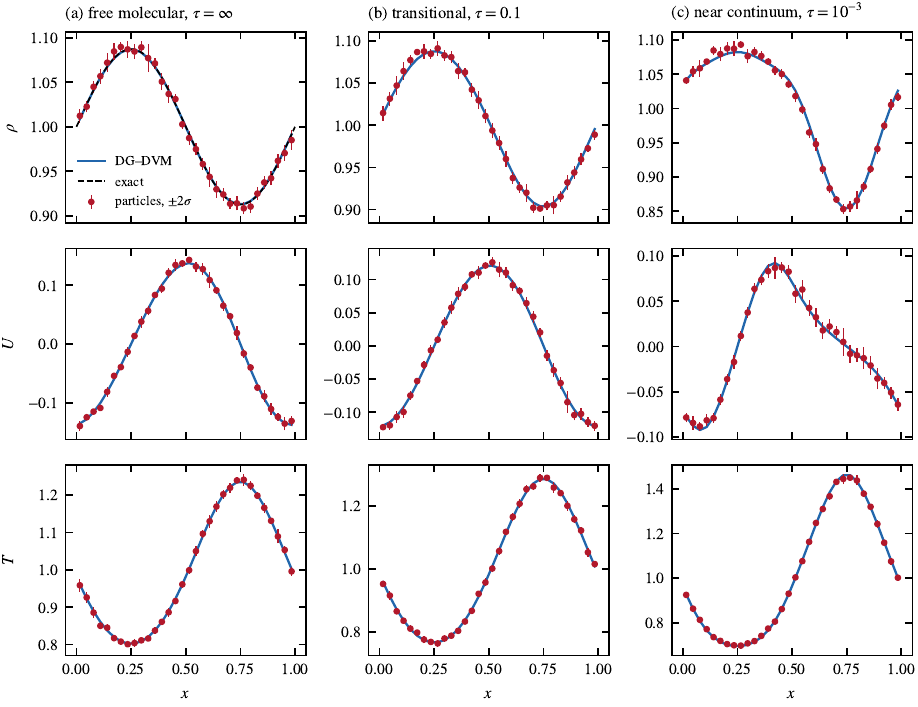}
\caption{BGK equation at $t=0.25$ from $\rho=1+0.3\sin2\pi x$, $U=0$, $T=1$: DG discrete-velocity
solution ($p=3$, 32 elements, 96 velocities) and mean of eight particle runs with
$2.5\times10^5$ particles each. Rows: density, velocity, temperature. Dashed: exact
free-streaming density.}
\label{fig:bgk}
\end{figure}

\begin{figure}[t]
\centering
\includegraphics[width=\textwidth]{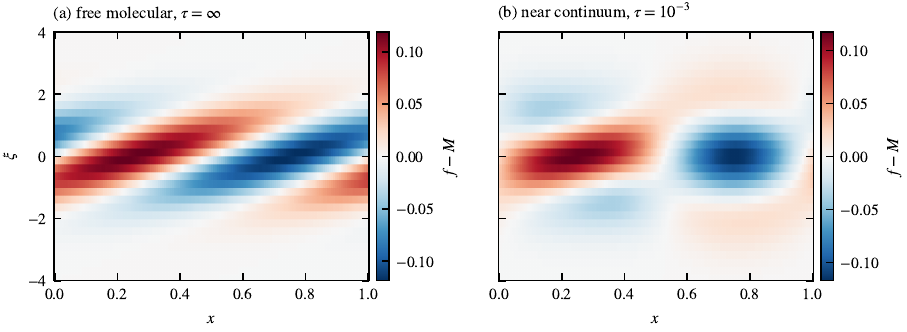}
\caption{Deviation of $f(x,\xi)$ from the global Maxwellian $M$ at $t=0.25$: (a) without
collisions, (b) at $\tau=10^{-3}$.}
\label{fig:phase}
\end{figure}

Figure~\ref{fig:bgk} shows the decay of a density wave in the free-molecular, transitional
($\tau=0.1$) and near-continuum ($\tau=10^{-3}$) regimes. The DG solution and the particle
method agree within the statistical error in all three.

The distribution function explains the difference between the regimes (Fig.~\ref{fig:phase}).
Without collisions the density wave is sheared in phase space: the density decays by phase
mixing, although $f$ itself is only transported. At $\tau=10^{-3}$ collisions keep $f$
close to a local Maxwellian, and the perturbation evolves as a sound wave.

\subsection{Sod shock tube}\label{sec:res-sod}

\begin{figure}[t]
\centering
\includegraphics[width=0.49\textwidth]{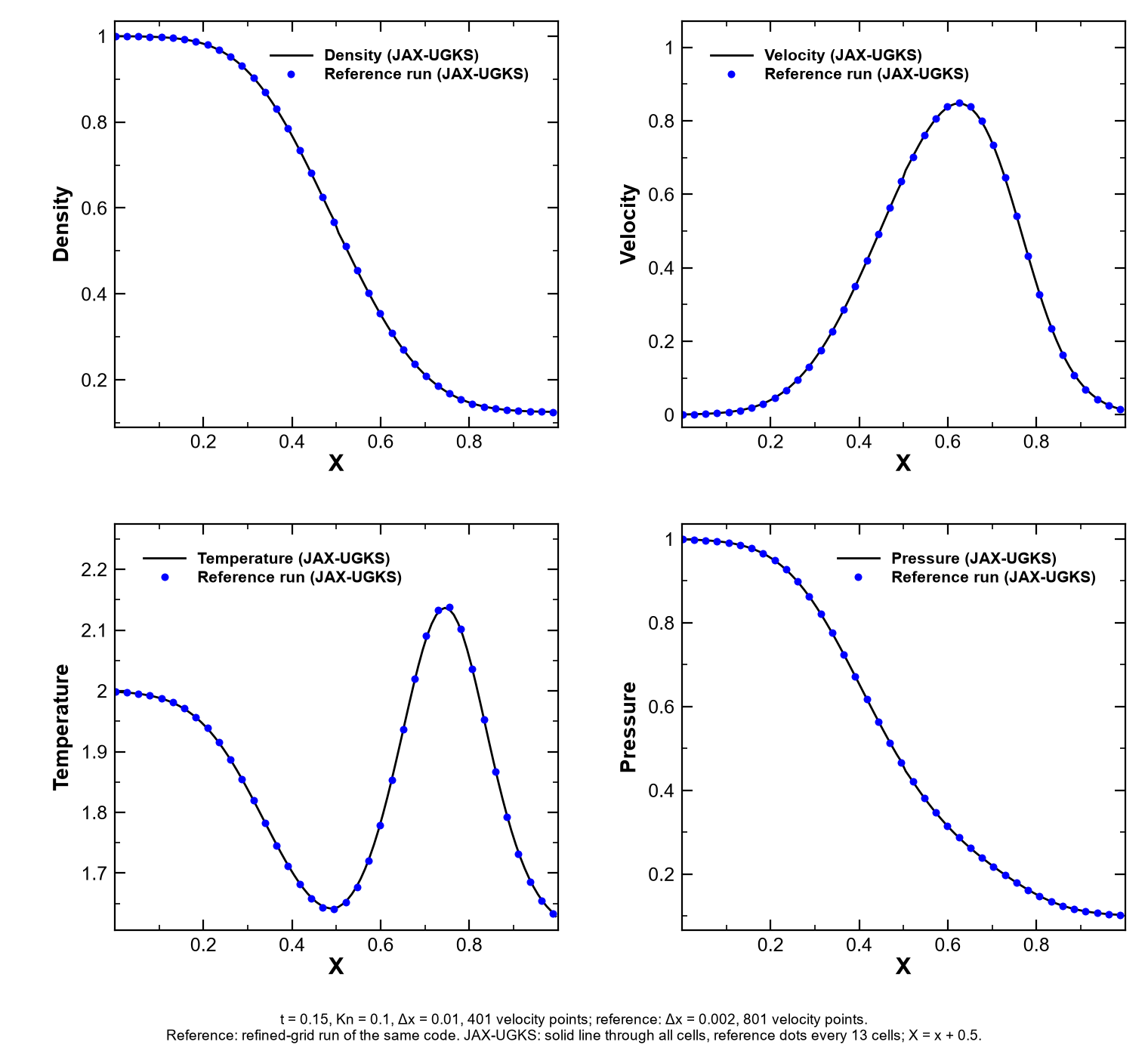}\hfill
\includegraphics[width=0.49\textwidth]{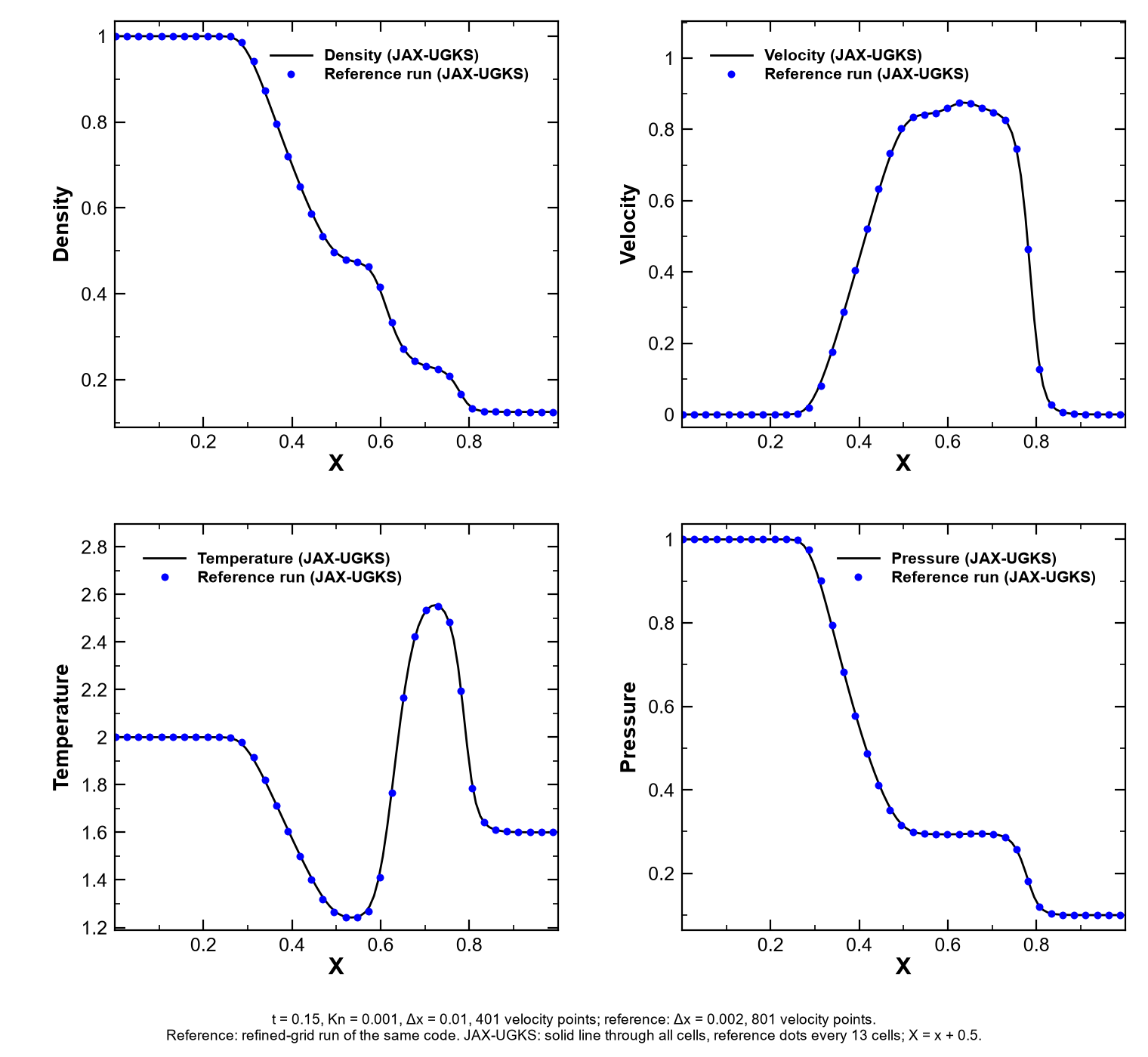}
\caption{Sod shock tube in argon at $t=0.15$, UGKS with $\Delta x=0.01$: $\Kn=0.1$ (left) and
$\Kn=10^{-3}$ (right). Lines: production run; dots: refined run of the same code.}
\label{fig:sod-rarefied}
\end{figure}

\begin{figure}[t]
\centering
\includegraphics[width=0.66\textwidth]{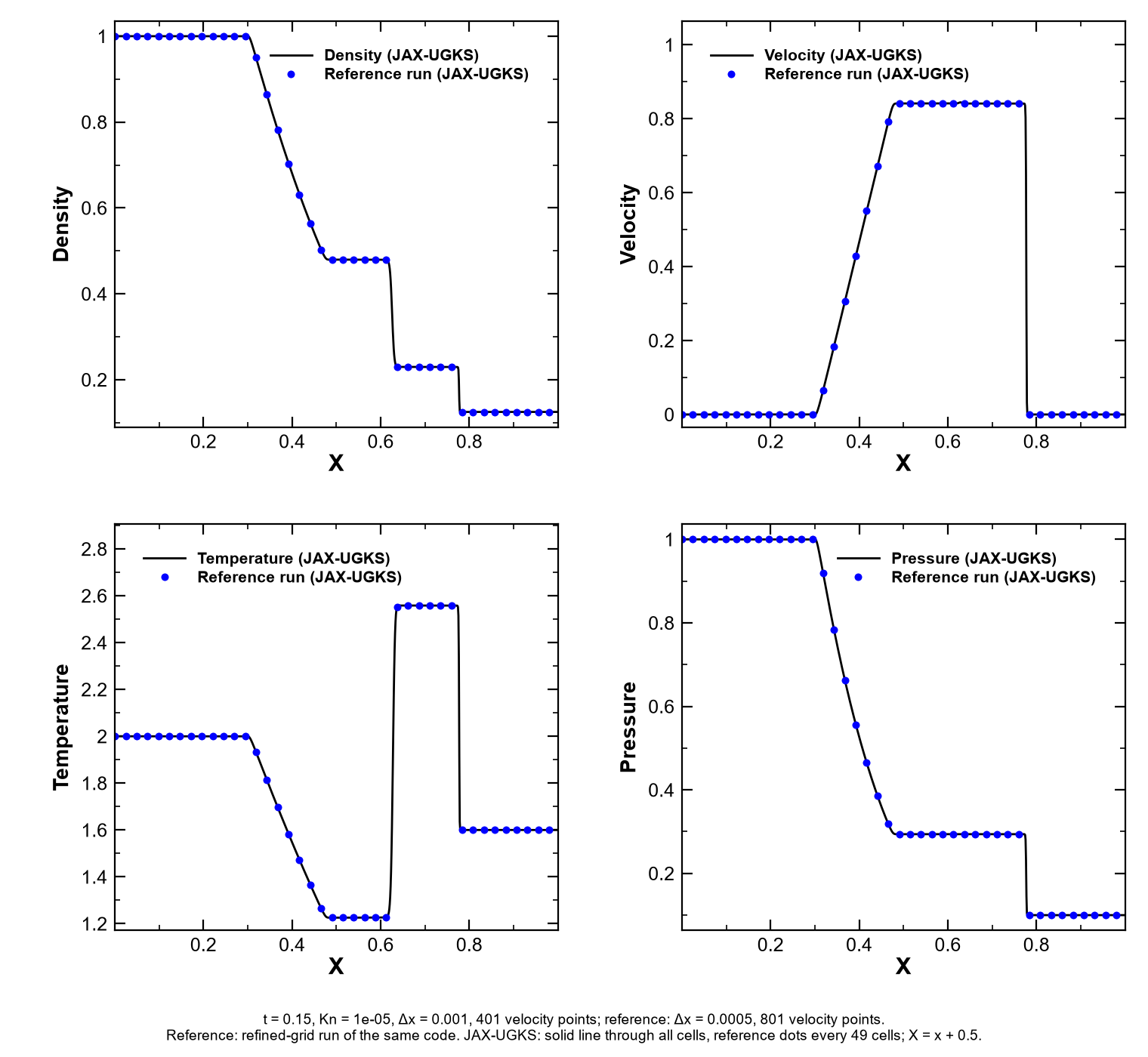}
\caption{Sod shock tube at $\Kn=10^{-5}$, UGKS with $\Delta x=0.001$ and 401 velocities (lines);
refined run with $\Delta x=0.0005$ and 801 velocities (dots).}
\label{fig:sod-continuum}
\end{figure}

The Sod problem \cite{sod1978} is computed in the set-up of \cite{liu2020}: argon
($\gamma=5/3$, $\omega=0.81$), $t=0.15$, 401 velocities on $[-10,10]$ and a CFL number of 0.9.
Figure~\ref{fig:sod-rarefied} shows the cases $\Kn=0.1$ and $10^{-3}$ on 100 cells, each
compared with a refined run of the same code. At $\Kn=0.1$ the rarefaction, contact and shock
are merged into one smooth non-equilibrium structure, and the temperature has a single smooth
maximum instead of the plateau between contact and shock. At $\Kn=10^{-3}$ the wave pattern of
the Euler equations emerges.

At $\Kn=10^{-5}$ (Fig.~\ref{fig:sod-continuum}) the time step exceeds the collision time of the
left state by a factor of 70 on 100 cells and of 7 on 1000 cells. The scheme remains stable
and conservative: the conservation errors are of order $10^{-16}$, and the moments of $f$ match
$\vect W$ to $6\times10^{-14}$. The $L^1$ density error against the exact Euler solution falls
from $6.5\times10^{-3}$ at $\Delta x=0.01$ to $1.2\times10^{-3}$ at $\Delta x=0.001$.

The same code reaches the opposite limit. In a separate study with $\gamma=1.4$ on 200 cells,
the $L^1$ density error is $4.0\times10^{-3}$ against the exact Euler solution at
$\Kn=10^{-4}$, and $3.1\times10^{-3}$ and $3.2\times10^{-3}$ against the exact free-molecular
solution at $\Kn=1$ and $10$.

\subsection{Normal shock structure}\label{sec:res-shock}

\begin{figure}[t]
\centering
\includegraphics[width=\textwidth]{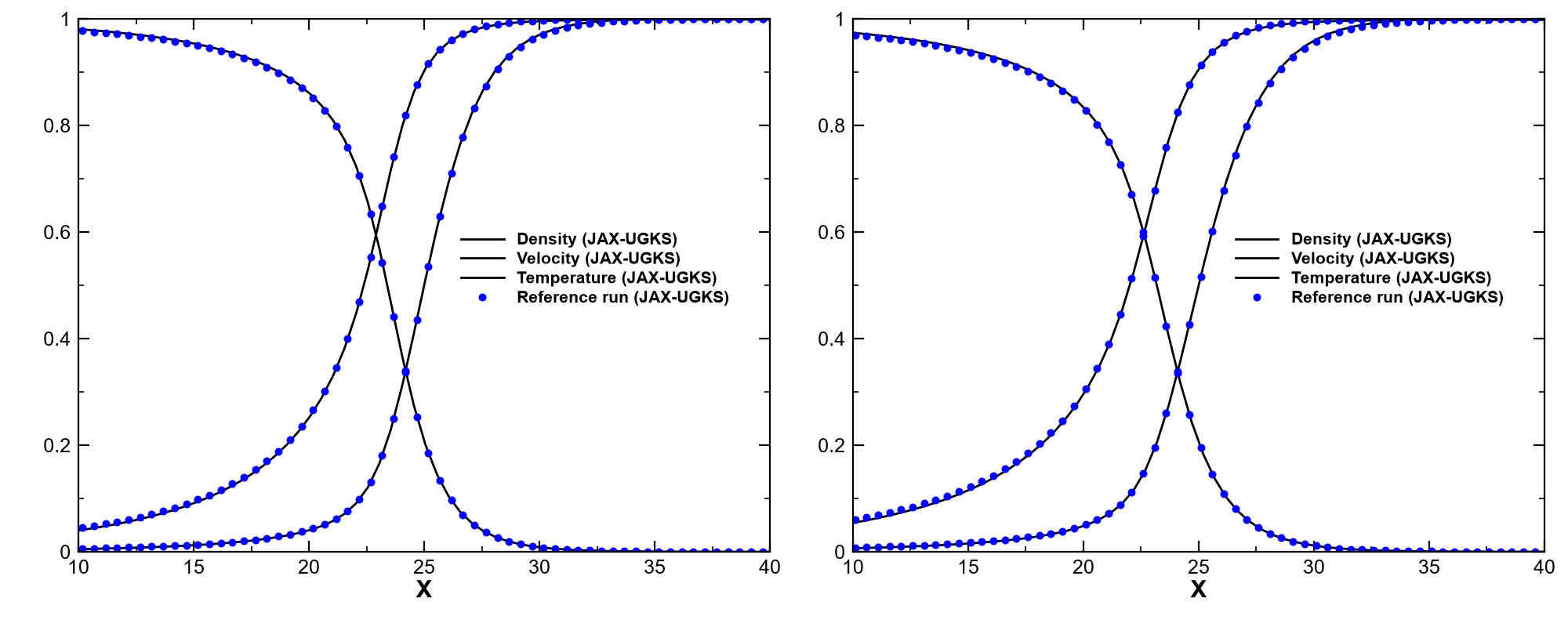}
\caption{Normal shock in argon at Mach 8 (left) and Mach 10 (right), $\Kn=1$: normalised
density, velocity and temperature, aligned at $\rho_n=0.5$. Lines: domain $[-25,25]$, 100 cells;
dots: extended domain $[-75,25]$, 200 cells.}
\label{fig:shock}
\end{figure}

The structure of a normal shock in argon at Mach 8 and 10 is a classical test of the
transitional regime \cite{liu2020}. Figure~\ref{fig:shock} compares the domain $[-25,25]$ of the
reference with an extended domain $[-75,25]$, in units of the upstream mean free path
$\lambda_1$. The aligned profiles differ by at most $4\times10^{-3}$ at Mach 8 and
$6\times10^{-3}$ at Mach 10. The maximum-slope thickness is $5.00\lambda_1$ and
$5.59\lambda_1$, respectively. Halving the velocity spacing changes the profiles by about
$10^{-5}$, and conservation holds to $5\times10^{-11}$.

The extended domain is needed for a physical reason. In the BGK model the temperature rises far
ahead of the shock: the normalised temperature reaches $10^{-3}$ already $49.8\lambda_1$ (Mach
8) and $58.6\lambda_1$ (Mach 10) upstream. On the short domain the inflow Maxwellian is
therefore not the local solution, and the shock drifts downstream at
$3$--$4\times10^{-3}$ of the downstream velocity. On the extended domain the drift falls to
$4\times10^{-5}$ and $1\times10^{-4}$.

\subsection{Lid-driven cavity}\label{sec:res-cavity}

\begin{figure}[t]
\centering
\includegraphics[width=0.8\textwidth]{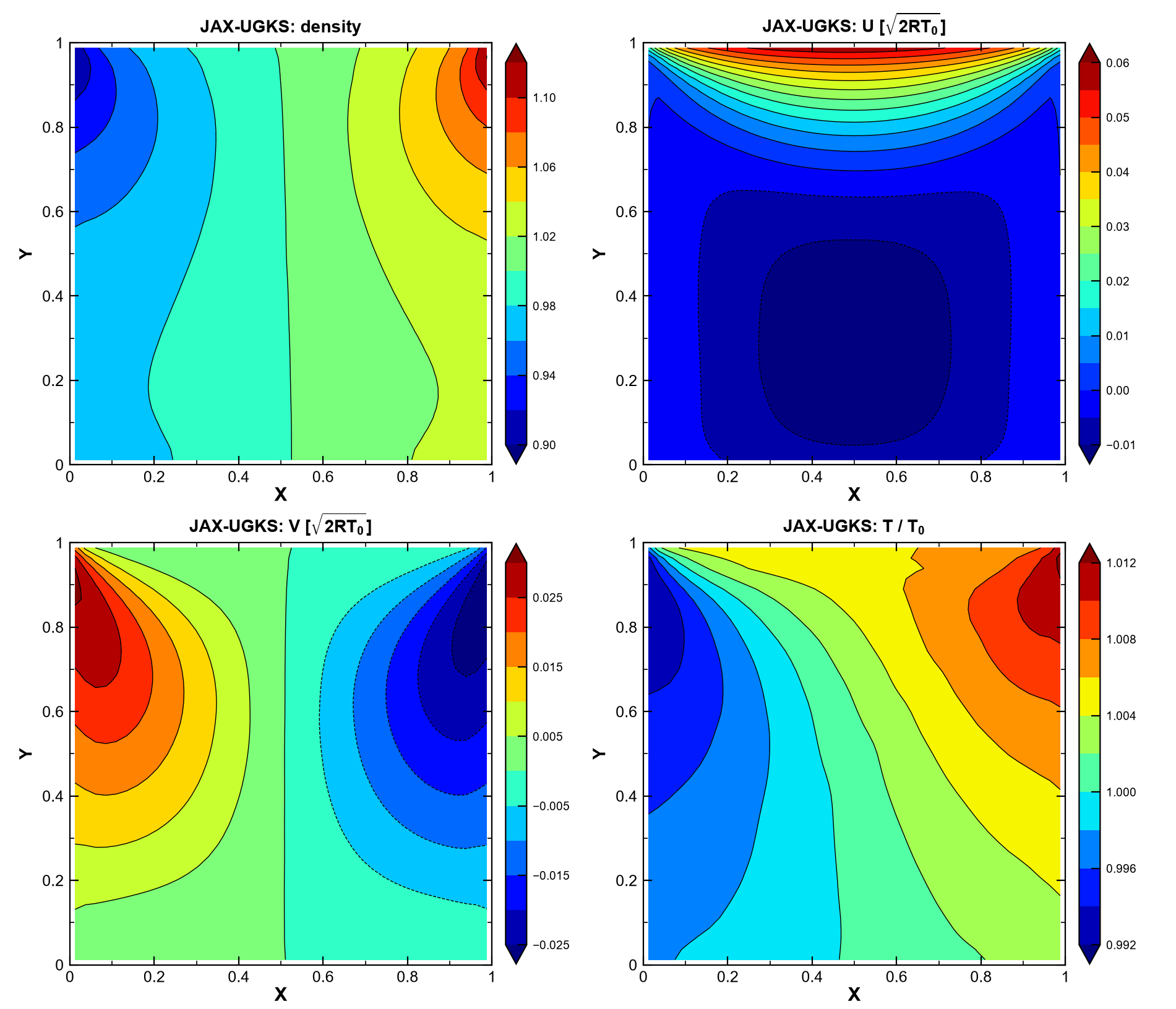}
\caption{Lid-driven cavity at $\Kn=1$ (argon): density, velocities in units of $\sqrt{2RT_0}$ and
temperature $T/T_0$. UGKS, $41\times41$ cells, $50^2$ velocities on $[-4,4]^2$.}
\label{fig:cavity}
\end{figure}

\begin{figure}[t]
\centering
\includegraphics[width=\textwidth]{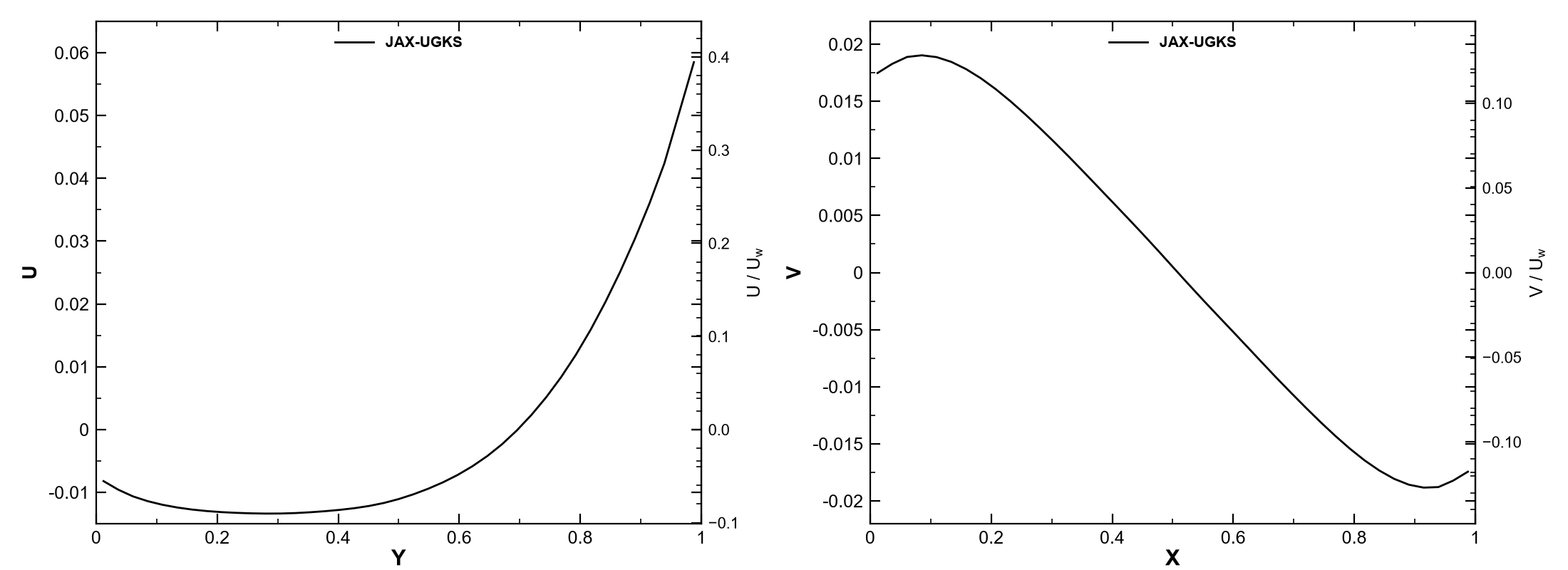}
\caption{Cavity at $\Kn=1$: horizontal velocity on $x=0.5$ (left) and vertical velocity on
$y=0.5$ (right), in units of $\sqrt{2RT_0}$ (left axes) and of the lid speed $U_w$ (right
axes).}
\label{fig:cavity-lines}
\end{figure}

\begin{table}[t]
\centering
\caption{Lid shear stress in the cavity at $\Kn=1$ under mesh and velocity refinement
(velocities on $[-4,4]^2$, zero-gradient ghost cells).}
\label{tab:cavity}
\small
\begin{tabular}{rrr}
\toprule
mesh & velocity grid & lid shear \\
\midrule
$21^2$ & $50^2$ & 0.048316 \\
$31^2$ & $50^2$ & 0.048367 \\
$41^2$ & $50^2$ & 0.048389 \\
$21^2$ & $64^2$ & 0.048255 \\
$21^2$ & $100^2$ & 0.048201 \\
$21^2$ & extrapolated, $\Delta v\to0$ & 0.048163 \\
\bottomrule
\end{tabular}
\end{table}

In two dimensions the lid-driven cavity of \cite{liu2020,zhu2019} is computed at $\Kn=1$, with
argon, diffuse walls at $T_0$ and a lid speed of 50\,m/s, i.e.\ $U_w=0.148\sqrt{2RT_0}$.
Figures~\ref{fig:cavity} and \ref{fig:cavity-lines} show the fields and the centreline
velocities; both agree visually with the published solutions. The gas is compressed and heated
near the downstream upper corner, and expanded and cooled near the upstream one.

Table~\ref{tab:cavity} shows the lid shear stress under refinement. Refining the mesh changes it
by $5\times10^{-5}$ and $2\times10^{-5}$. The velocity grid matters more. At a diffuse wall the
distribution jumps at zero normal velocity, so the wall fluxes are half-range integrals and the
midpoint rule has an error of order $\Delta v^2$. Extrapolation gives 0.048163, so the $50^2$
grid overestimates the lid shear by 0.32\,\%. In free-molecular Couette flow the same effect
raises the wall shear and the heat flux above their analytic values by $\Delta v^2/12$, to
within 1\,\%. It is the half-range error that double-Gauss ordinates remove in
Sect.~\ref{sec:angular}.

\subsection{Neutral transport in a divertor leg}\label{sec:res-neutrals}

\begin{figure}[t]
\centering
\includegraphics[width=\textwidth]{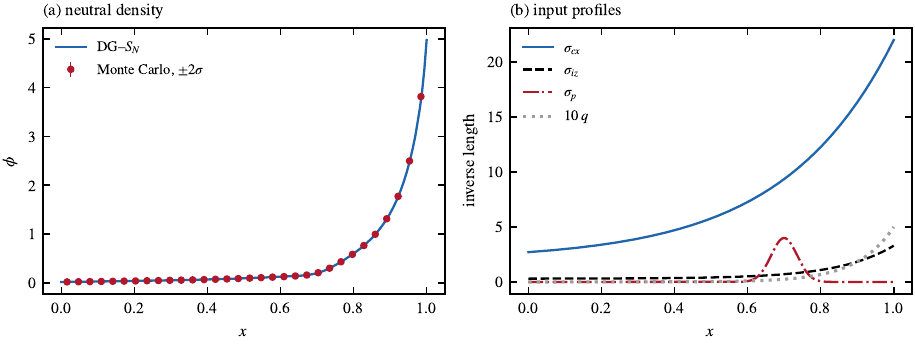}
\caption{Divertor leg: (a) neutral density, DG--$S_N$ ($p=3$, 32 elements, 32 ordinates) and
Monte Carlo ($6.4\times10^6$ particles); (b) input profiles.}
\label{fig:neutral}
\end{figure}

\begin{table}[t]
	\centering
	\caption{Particle balance of the divertor leg (total source 1.05).
		Monte Carlo results are reported as the mean \(\pm\) standard
		error of 32 replicas. The standardised difference \(z\) is
		defined in Eq.~\eqref{eq:z}.}
	\label{tab:nbalance}
	
	\small
	\setlength{\tabcolsep}{4pt}
	
	\begin{tabular}{lrrrr}
		\toprule
		Method & Ionised & Pumped (duct) & Pumped (wall) & Core leakage \\
		\midrule
		DG--\(S_N\)
		& \(0.88558\)
		& \(0.07902\)
		& \(0.07631\)
		& \(0.009088\) \\
		Monte Carlo
		& \(0.88578 \pm 0.00015\)
		& \(0.07892 \pm 0.00010\)
		& \(0.07621 \pm 0.00010\)
		& \(0.009078 \pm 0.000034\) \\
		\(z\)
		& \(+1.38\)
		& \(-0.97\)
		& \(-0.94\)
		& \(-0.29\) \\
		\bottomrule
	\end{tabular}
\end{table}

The test case is a model divertor leg on $x\in(0,1)$ in which charge exchange and ionisation
rise towards the target,
\begin{equation}\label{eq:case}
\begin{aligned}
\sigma_{cx}&=2+20\,e^{-(1-x)/0.3}, &\qquad \sigma_{iz}&=0.3+3\,e^{-(1-x)/0.15},\\
\sigma_p&=4\,e^{-((x-0.7)/0.05)^2}, & q&=0.5\,e^{-(1-x)/0.1},
\end{aligned}
\end{equation}
with $R=0.9$ and $\Gamma=1$. The maximum scattering ratio is 0.93. All lengths are in units of
the leg length.

Figure~\ref{fig:neutral} shows the neutral density and the input profiles. The density is
highest near the target, where the atoms are recycled, and decays upstream as they are ionised
and pumped. Of the total source of 1.05, 84\,\% is ionised, 15\,\% is pumped, in nearly equal
parts by the duct and the wall, and 0.9\,\% escapes towards the core
(Table~\ref{tab:nbalance}). The discrete balance closes to $6\times10^{-16}$.

The comparison with $32\times2\times10^5$ Monte Carlo histories gives $z_{\mathrm{RMS}}=0.82$ for
the density, and every term of the balance lies within 1.4 standard errors. The two codes share
no discretisation, so this is a strong check of both.

\subsection{Gradient-based design}\label{sec:res-design}

\begin{figure}[t]
\centering
\includegraphics[width=\textwidth]{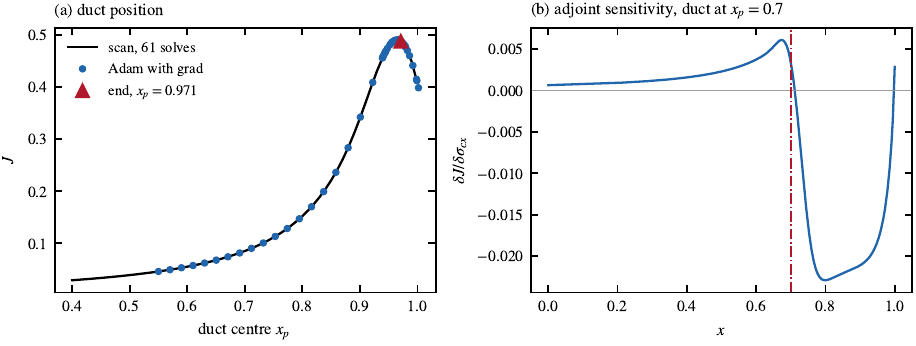}
\caption{(a) Pumped atoms $J$ vs duct position for a fully reflecting target: scan and path of
the gradient-based optimisation. (b) Adjoint sensitivity of $J$ to the charge-exchange profile
for a duct at $x_p=0.7$.}
\label{fig:design}
\end{figure}

As a minimal design problem, pumping is maximised over the duct position $x_p$ for a fully
reflecting target, $R=1$. The Adam method \cite{kingmaba2015}, driven by the gradient of
Eq.~\eqref{eq:adjoint}, moves the duct from $x_p=0.55$ to $0.971$ in 60 evaluations
(Fig.~\ref{fig:design}a). A scan with 61 solves places the optimum at 0.97. The optimum
reflects a simple trade-off: the neutral density is highest near the target, but part of a duct
centred too close to it lies outside the leg.

A single reverse-mode pass gives the sensitivity to the whole charge-exchange profile
(Fig.~\ref{fig:design}b). For a duct at $x_p=0.7$, additional charge exchange just upstream of
the duct increases pumping, because it scatters atoms back, whereas additional charge exchange
in most of the region between the duct and the target reduces it, because fewer atoms reach the duct. Such maps show
which parts of a plasma profile a design depends on, at the cost of one extra solve rather than
one solve per parameter.

\section{Conclusions}\label{sec:conclusions}

Three deterministic kinetic solvers were developed in JAX and applied to rarefied gas flows and
to neutral transport in a divertor leg. The main conclusions are as follows.
\begin{enumerate}
\item Discrete velocities and ordinates become a vectorised array axis, and time steps and
transport sweeps become compiled loops. The DG solvers converge at the design order $p+1$ for
advection and for neutral transport with variable cross-sections.
\item A sampled Maxwellian conserves mass, momentum and energy only on sufficiently fine and
wide velocity grids; on coarse grids its moment error reaches $4\times10^{-2}$. The discrete
Maxwellian conserves them to round-off on every grid tested.
\item Wall fluxes are half-range integrals and need a half-range quadrature. Full-range
ordinates limit them to second order, whereas double-Gauss ordinates reach $10^{-12}$ with 64
points. On uniform velocity grids the same effect causes a 0.3\,\% error of the lid shear in the
cavity.
\item The UGKS covers the Sod problem from $\Kn=10^{-5}$ to $10$, with time steps of up to 70
collision times. For strong normal shocks the BGK temperature precursor extends 50--60 mean
free paths upstream, so a domain that is too short produces a drifting shock.
\item In the divertor leg all terms of the particle balance agree with the Monte Carlo
reference within 1.4 standard errors. For the BGK equation the same statistical test revealed a
cell-size bias in the particle method.
\item Implicit differentiation gives gradients that match finite differences to $10^{-6}$. With
them the optimal duct position is found to within the resolution of a brute-force scan.
\end{enumerate}

For applications, these results mean that a deterministic neutral solver can supply noise-free
solutions together with the sensitivities needed for divertor design. The study is limited to
one- and two-dimensional problems and to the BGK collision model. The neutral model is
one-speed: charge exchange re-emits atoms isotropically at the same speed, and neutral--neutral
collisions are neglected, so energy transport and the build-up of neutral pressure are not
captured. Natural extensions are energy-resolved charge exchange, which couples the neutrals to
the ion temperature, neutral--neutral collisions, sweeps on unstructured two- and
three-dimensional meshes, diffusion-synthetic acceleration \cite{adamslarsen2002}, and the
coupling to plasma profiles from an edge code.

\section*{Code availability}

The source code of the three solvers and of the Monte Carlo reference codes, together with
scripts and data for the main test cases, is available under the MIT licence at
\url{https://github.com/Satyvir-Singh/JAX_Kinetic_Solver}. Version 0.1.0 is archived on Zenodo
\cite{singh2026jax}. The computations
were carried out with JAX 0.12 in double precision on a laptop CPU.

\section*{Declaration on the use of AI tools}

Parts of the software and of the text were developed with the assistance of an AI tool (Claude,
Anthropic). The authors checked all code, results and text and take full responsibility for the
content.

\bibliographystyle{unsrtnat}
\bibliography{references}

\end{document}